\documentclass[aps,pra,reprint,amsmath,amssymb,nofootinbib]{revtex4-2}

\usepackage{graphicx}
\usepackage{booktabs}
\usepackage{amsthm}
\usepackage[dvipsnames]{xcolor}
\usepackage[colorlinks=true,linkcolor=NavyBlue,citecolor=NavyBlue,urlcolor=NavyBlue]{hyperref}

\newtheorem{lemma}{Lemma}
\newtheorem{proposition}{Proposition}
\newcommand{\DS}{\mathrm{DS}}
\newcommand{\AR}{\mathrm{AR}}
\newcommand{\thc}{\theta_{\mathrm{cut}}}

\begin{document}

\title{Counterdiabatic gates inside bias-field quantum optimization:\texorpdfstring{\\}{ }
An in-loop classical null test on treewidth-two benchmarks}

\author{Gerhard Hellstern}
\email{gerhard.hellstern@dhbw-stuttgart.de}
\affiliation{Duale Hochschule Baden-W\"urttemberg (DHBW) Stuttgart, Stuttgart, Germany}

\date{December 29, 2026}

\begin{abstract}
Bias-field digitized counterdiabatic quantum optimization (\texttt{BF-DCQO}) has been reported to outperform classical heuristics and quantum annealing on a one-dimensional three-body spin glass with $156$ qubits on IBM hardware [Romero et al., Commun.\ Phys.\ \textbf{8}, 348 (2025)]. We test what its multi-qubit counterdiabatic gates contribute inside the iterative loop. We replace the circuit with gate-free classical samplers and compare them with a matrix-product-state simulation of the full protocol on $30$ paired disorder seeds with $156$ and $433$ spins. At the published shot budget, the gates reduce the residual error of an uncorrelated sampler four- to sevenfold (1.7-fold at the coarsest gate cutoff). Against a sampler that learns three-spin correlations from selected samples only, the pre-specified comparison at $433$ spins depends on the shot budget and on a cutoff convention that the original work leaves open: the circuit is better at small budgets, the classical sampler at large ones. In a further control, the advantage at small budgets disappears once the classical sampler knows the couplings. A thermal sampler that receives the same feedback as the circuit, and whose temperature is matched to the mean energy of the circuit in the first iteration, reaches a lower residual error at every size, cutoff, and budget we ran. At $433$ spins, this persists when the energy is matched in every iteration, and against a sampler with a single local sweep per shot the circuit has no detectable advantage. On these instances, the gates thus supply coupling information that a classical sampler supplies at least as well. All one-dimensional benchmark families have treewidth two: dynamic programming solves them in milliseconds, and a level-3 Sherali--Adams linearization lets Gurobi certify optimality at the root node.
\end{abstract}

\maketitle

\section{Introduction}
\label{sec:intro}

Higher-order binary optimization, in which three- or more-body spin products enter the cost function directly, is often proposed as a setting where near-term quantum algorithms could beat classical solvers~\cite{Abbas2024}. A recent example is bias-field digitized counterdiabatic quantum optimization (\texttt{BF-DCQO})~\cite{Cadavid2025,Romero2025}, which adds iterated bias fields to digitized counterdiabatic quantum optimization~\cite{Hegade2022dcqo}. Like the linear-ramp quantum approximate optimization algorithm (QAOA)~\cite{MontanezBarrera2025lrqaoa,Dehn2026lrqaoa}, it follows a fixed, annealing-inspired schedule instead of variationally optimized circuit parameters. Each iteration prepares a tilted product state, an idea related to longitudinal bias fields in quantum annealing~\cite{Grass2019} and to warm starts of variational algorithms~\cite{Egger2021}. It then applies a truncated first-order counterdiabatic circuit and measures bitstrings. The magnetizations of the lowest-energy fraction of these bitstrings are fed back as longitudinal bias fields for the next iteration. Romero et al.~\cite{Romero2025} ran the protocol on IBM hardware and on matrix-product-state (MPS) emulators. Their benchmarks are one-dimensional three-body spin glasses with $N = 156$ and $N = 433$ spins, a one-dimensional weighted MAX 3-SAT chain, and dense $25$-variable MAX 3-SAT instances on an ion-trap emulator, which we do not consider. For the $156$-spin spin glass, they report better solutions than simulated annealing, tabu search, CVaR-QAOA (QAOA with a conditional-value-at-risk objective), and a D-Wave annealer; the $433$-spin runs are noiseless MPS emulations, which they present as evidence of feasibility. They also expect commercial solvers such as Gurobi and CPLEX to suffer from the overhead of reducing three-body terms to quadratic form~\cite[p.~6]{Romero2025}.

Several later studies have questioned the advantage claims around \texttt{BF-DCQO}. Farr\'e et al.~\cite{Farre2025dwave} obtained the $156$-qubit spin-glass instance of Ref.~\cite{Romero2025}, which they have since made public, and noted that it is a chain rather than a subgraph of the heavy-hex lattice. They solved it exactly with a tree-decomposition solver and showed that a current D-Wave annealer finds better solutions faster. They also replaced the quantum subroutine in every iteration by a trivial classical subsolver (\texttt{BF-Null}), a single greedy sweep from a random start on the cost function shifted by the bias fields, and found similar or better solution quality. Paw\l{}owski et al.~\cite{Pawlowski2025veloxq} generated their own instances of the one-dimensional spin glass and of the weighted MAX 3-SAT chain of Ref.~\cite{Romero2025}; their classical heuristic solver improved on the published \texttt{BF-DCQO} results both in solution quality and in the problem sizes it handled. Tuziemski et al.~\cite{Tuziemski2025limits} showed that a runtime advantage reported for related heavy-hex instances~\cite{Chandarana2025runtime} disappears under complete runtime accounting and stronger baselines. They also stated a \emph{hybrid null hypothesis} as a general principle: one should test whether replacing the quantum subroutine of a hybrid method by a purely classical counterpart yields comparable or better performance. Finally, the developers of \texttt{BF-DCQO} have built a hybrid pipeline around it~\cite{Chandarana2025hsqc}. In an end-to-end benchmark, they and coauthors have since reported that an enhanced parallel-tempering code and a GPU solver reach or surpass this pipeline. They note that isolating the contribution of the quantum stage would require replacing it by a classical surrogate~\cite{Chandarana2026quest}.

This paper addresses two questions that these studies leave open for the benchmarks of Ref.~\cite{Romero2025}:
\begin{enumerate}
\item Are all one-dimensional benchmark families classically easy, and does this extend to the commercial solvers that Ref.~\cite{Romero2025} expects to struggle?
\item Do the counterdiabatic gates contribute anything \emph{inside the iterative loop} that a classical sampler matched to the three-spin cliques of the cost function does not?
\end{enumerate}
The first question asks whether these benchmarks can show an advantage at all; the second asks what the gates contribute within them. For the first question, we prove that all three families have treewidth two and that a level-3 Sherali--Adams linearization is exact at the root node (Sec.~\ref{sec:exact}). For the second, we carry out the hybrid null test of Ref.~\cite{Tuziemski2025limits} at the level of individual iterations. We replace the circuit by two gate-free estimation-of-distribution algorithms (EDAs)~\cite{Larranaga2002,Muehlenbein1999}: one is uncorrelated, the other is matched to the three-spin cliques of the interaction hypergraph. EDAs with learned dependency models, such as MIMIC~\cite{DeBonet1997} or the Bayesian optimization algorithm~\cite{Pelikan1999}, are the natural classical counterpart of a loop that samples, selects an elite, and refits. On a chain of treewidth two, the Boltzmann distribution of the cost function factorizes exactly over the triplet junction tree~\cite{Muehlenbein1999}; for the elite selected by truncation in the loop, this factorization is a modeling assumption. We compare both samplers with an MPS simulation of all eleven iterations on $30$ paired disorder seeds (Sec.~\ref{sec:null}). As further controls, we run two samplers that use the couplings directly in the same loop: the \texttt{BF-Null} subsolver of Ref.~\cite{Farre2025dwave} and a thermal sampler matched in energy to the circuit, together with a local variant of it. We also repeat the comparison on the public instance. Section~\ref{sec:sensitivity} documents how strongly the re-implementation depends on two underspecified details, the gate-cutoff convention and Trotter folding, and on one deviation from Ref.~\cite{Romero2025}, the time points at which the Trotter steps are evaluated.

We make no claim about hardware noise, about the heavy-hex instances of Refs.~\cite{Chandarana2025runtime,Tuziemski2025limits}, or about \texttt{BF-DCQO} on problems of large treewidth. Our results concern the first-order, impulse-regime counterdiabatic circuit of Refs.~\cite{Cadavid2025,Romero2025} with three Trotter steps and a gate cutoff, not counterdiabatic driving in general.

\section{Setting}
\label{sec:setting}

\paragraph*{Benchmarks.}
The cost function is a three-body Ising Hamiltonian on an open chain,
\begin{equation}
\begin{split}
H_f(s) ={}& \sum_{i=1}^{N} h_i s_i + \sum_{i=1}^{N-1} J_{i,i+1} s_i s_{i+1} \\
&+ \sum_{i=1}^{N-2} J_{i,i+2} s_i s_{i+2} + \sum_{i=1}^{N-2} K_{i} s_i s_{i+1} s_{i+2},
\end{split}
\label{eq:hf}
\end{equation}
with $s_i \in \{\pm 1\}$. For the spin glasses (NN HUBO), $h_i$, $J_{i,i+1}$, and $K_i$ are drawn from $\mathcal{N}(0,1)$, and there are no next-nearest-neighbor two-body terms ($J_{i,i+2} = 0$)~\cite{Romero2025}. The weighted MAX 3-SAT chain (MW3S) is built from clauses on consecutive triplets; expanding a clause produces all terms of Eq.~\eqref{eq:hf}, including $J_{i,i+2}$. We follow Eq.~(16) of Ref.~\cite{Romero2025}, with the sign reversed so that the problem becomes a minimization: clause $i$ contributes $-(w_i/8)\prod_{r=0}^{2}(1 + a_{i,r} s_{i+r})$, with random signs $a_{i,r} \in \{\pm 1\}$ and a weight $w_i$ drawn uniformly from $[0, 1]$. A clause thus lowers the energy by $w_i$ for exactly one of the eight assignments of its triplet. Ref.~\cite{Romero2025} calls these terms MAX 3-SAT clauses, although a disjunctive clause would instead penalize a single assignment. With Eq.~(16), neighboring clauses compete: the ground states of our instances collect on average $58\,\%$ of the total clause weight. Of the instances of Ref.~\cite{Romero2025}, only the $156$-spin spin glass is public, through Ref.~\cite{Farre2025dwave}; we run the protocol on it in Sec.~\ref{sec:null}. Otherwise, we draw our own instances from the same distributions (instance seed $42 + s$ for the spin glasses and $101 + s$ for MW3S, $s = 0,\dots,29$; sampler seed $77 + s$). All other comparisons with published numbers are therefore comparisons across different disorder realizations.

\paragraph*{Metrics.}
We measure solution quality relative to the exact ground-state energy $E_0$, which we obtain by dynamic programming. We report two quantities that Ref.~\cite{Romero2025} also uses. The residual error $\DS = 1 - E_{\min}/E_0$, called distance to solution there, uses the lowest sampled energy $E_{\min}$ over all eleven iterations; Ref.~\cite{Romero2025} reports it per iteration. The approximation ratio $\AR = \bar E/E_0$ uses the mean energy $\bar E$ of the samples of the last iteration. The shot budget $n_{\mathrm{shots}}$ is the number of shots per iteration; the published runs use $n_{\mathrm{shots}} = 10\,000$.

\paragraph*{Protocol.}
\texttt{BF-DCQO} runs eleven iterations $r = 1,\dots,11$, each consisting of four steps.
\begin{enumerate}
\item \emph{Initial state.} The iteration prepares the product ground state of $\tilde H_i^{(r)} = \sum_j (h^x_j \sigma^x_j - h^{b,(r)}_j \sigma^z_j)$. Here $\sigma^x_j$ and $\sigma^z_j$ are Pauli operators on spin $j$, $h^x_j = -1$ is a transverse field, and $h^{b,(r)}_j$ is a longitudinal bias field, with $h^{b,(1)}_j = 0$. Each spin then has $\langle\sigma^z_j\rangle_{\mathrm{init}} = h^b_j/\sqrt{(h^b_j)^2+1}$. Ref.~\cite{Romero2025} writes $+h^b_j\sigma^z_j$ with the update $h^b_j = -\langle\sigma^z_j\rangle$; the two conventions are equivalent.
\item \emph{Counterdiabatic circuit.} The circuit is derived from the interpolation $H(\lambda) = (1-\lambda)\tilde H_i + \lambda H_f$ with the schedule $\lambda(t) = \sin^2[\tfrac{\pi}{2}\sin^2(\pi t/2T)]$ and $T = 1$~\cite{Romero2025}. The counterdiabatic term $\dot\lambda A_\lambda$~\cite{Demirplak2003,Berry2009}, where $A_\lambda$ is the adiabatic gauge potential~\cite{Kolodrubetz2017}, is designed to suppress transitions between instantaneous eigenstates. \texttt{BF-DCQO} works in the impulse regime~\cite{Cadavid2025}, called the fast-evolution regime in Ref.~\cite{Romero2025}: the evolution time is so short that the counterdiabatic term, which scales with $\dot\lambda \propto 1/T$, dominates $H(\lambda)$. Only this term is then applied, and $H(\lambda)$ itself is omitted. To first order, $A_\lambda = \alpha_1(\lambda) O_1$ with $O_1 = i[\tilde H_i, H_f]$~\cite{Sels2017,Claeys2019,Hegade2021,Cadavid2025}. We compute the variational coefficient $\alpha_1(\lambda) = -\Gamma_1/\Gamma_2(\lambda)$ with the exact expression for $\Gamma_2$ in Eq.~(S3) of Ref.~\cite{Romero2025} (definitions in Appendix~\ref{app:proofs}); a unit test checks $\Gamma_1$ and $\Gamma_2$ against exact Hilbert-space traces at $N = 6$. Through $\Gamma_2$, $\alpha_1$ depends on the bias field. With three Trotter steps $m = 1, 2, 3$ of length $\Delta t = T/3$, the circuit is $U_{\mathrm{CD}} = \prod_{m=1}^{3} \exp(-i\beta_m O_1)$ with $\beta_m = \Delta t\,\dot\lambda_m \alpha_1(\lambda_m)$. Since $\Delta t \propto T$ and $\dot\lambda \propto 1/T$, these angles do not depend on $T$. We evaluate $\lambda_m$ and $\dot\lambda_m$ at the midpoint $t_m = (m - \tfrac12)\Delta t$ of step $m$; Eq.~(7) of Ref.~\cite{Romero2025} evaluates them at the end point $m\Delta t$ (Sec.~\ref{sec:sensitivity}). The operator $O_1 = \sum_P o_P P$ is a sum of Pauli strings $P$ of the form $\sigma^y_j$, $\sigma^y_j\sigma^z_k$, and $\sigma^y_j\sigma^z_k\sigma^z_l$. Each Trotter step is implemented as a product of rotations $\exp(-i a P)$ with angle $a = \beta_m o_P$. Rotations with $|a| < \thc$ are dropped; how $\thc$ relates to the published cutoff is described below.
\item \emph{Measurement.} The circuit is sampled $n_{\mathrm{shots}}$ times in the computational basis.
\item \emph{Bias update.} The CVaR elite (named after the conditional value at risk~\cite{Barkoutsos2020}) consists of the $1\,\%$ lowest-energy samples, and $\langle \sigma^z_j \rangle_{\mathrm{CVaR}}$ denotes the mean of $s_j$ over the elite. For $r \le 9$, the next bias field is $h^{b,(r+1)}_j = \langle \sigma^z_j \rangle_{\mathrm{CVaR}}$. It tilts each spin toward the value preferred by the elite. Since $|h^b_j| \le 1$, the initial polarization $|\langle\sigma^z_j\rangle_{\mathrm{init}}|$ is then at most $1/\sqrt2$.
\end{enumerate}
The last iteration uses a signed bias, $h^{b,(11)}_j = \kappa\,\mathrm{sgn}\langle\sigma^z_j\rangle_{\mathrm{CVaR}}$ with $\kappa = 5$ and the elite of iteration~$10$, as in Ref.~\cite{Romero2025}; a tie, $\langle\sigma^z_j\rangle_{\mathrm{CVaR}} = 0$, keeps the sign of the previous bias field, or gives $+1$ if that field vanishes as well. It raises the initial polarization to $\kappa/\sqrt{\kappa^2+1} \approx 0.98$.

\paragraph*{Quantum simulation.}
We simulate all eleven iterations with the MPS simulator \texttt{CircuitMPS}~\cite{Vidal2003,Schollwoeck2011} of \texttt{quimb} 1.15.0~\cite{Gray2018quimb} (Python 3.12.12, NumPy 2.3.5, SciPy 1.16.3) at bond dimension $\chi = 16$. Bitstrings are drawn by exact sequential Born-rule sampling. Two checks support this choice. At $N = 156$ (seed~0), $\chi \in \{8, 16, 32\}$ give identical results to four decimals, and the sampler agrees with exact statevector sampling at $N = 14$. In a further check at $N = 433$ (both cutoff conventions, $10\,000$ shots, seeds $0$--$4$), $\chi \in \{16, 32, 64\}$ give bit-identical $\DS$ and $\AR$. For the same ten runs (folded circuits), we replayed every circuit into an MPS without bond limit. In all $110$ states (eleven iterations each), both the simulated and the untruncated state have bond dimension at most $8$, so the limit $\chi = 16$ is never reached, and the discarded Schmidt weight at $\chi = 16$ is zero. The simulated states differ from the untruncated ones by an infidelity $1 - F \le 1.3 \times 10^{-7}$, which stems from the singular-value cutoff of $10^{-9}$. By default, we merge the three Trotter steps: each Pauli string $P$ then appears once, with the summed angle $a = o_P\sum_m \beta_m$, and the cutoff acts on this angle. We call this the \emph{folded} circuit. Within a step, all single-qubit rotations come first, then the two-body and then the three-body rotations. In both blocks, the terms follow the chain from left to right, and the strings of a term are ordered by the position of $\sigma^y$, also from left to right. Section~\ref{sec:sensitivity} also reports the \emph{unfolded} circuit, in which each step keeps its own rotations and the cutoff acts on each step separately.

\begin{figure*}[t]
\includegraphics[width=0.9\textwidth]{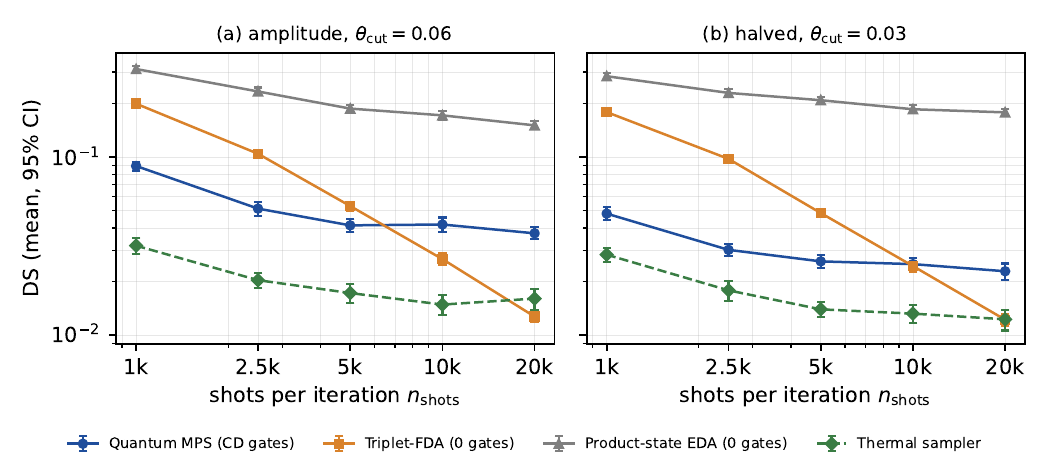}
\caption{Residual error $\DS$ (best sample over eleven iterations; mean and percentile bootstrap $95\,\%$ confidence interval of each mean over $30$ seeds; the intervals do not use the pairing by seed, on which the tests in the text are based) versus shots per iteration at $N = 433$, for quantum MPS with counterdiabatic gates (folded, $\chi = 16$), the gate-free triplet FDA, the gate-free product-state EDA, and the thermal sampler with matched temperature (dashed). (a)~Amplitude convention, $\thc = 0.06$. (b)~Halved convention, $\thc = 0.03$.}
\label{fig:budget}
\end{figure*}

\paragraph*{Cutoff conventions.}
The cutoff can be applied in two ways, depending on which angle is compared with $\thc$. Eq.~(7) of Ref.~\cite{Romero2025} drops a term when $|\gamma_j \Delta t| \bmod 2\pi < \theta_{\mathrm{pub}}$, where $\gamma_j\Delta t$ is the coefficient $a$ in $\exp(-i a P)$ and $\theta_{\mathrm{pub}}$ is the published cutoff ($0.06$ at $N = 433$; $0.13$ for the $156$-spin hardware run). Using $\thc = \theta_{\mathrm{pub}}$ as the threshold for $|a|$ is the \emph{amplitude convention}. A rotation gate $R_P(\phi) = \exp(-i\phi P/2)$, however, carries the angle $\phi = 2a$. Comparing $\phi$ with $\theta_{\mathrm{pub}}$ is therefore equivalent to $\thc = \theta_{\mathrm{pub}}/2$, which we call the \emph{halved convention}. The original BF-DCQO paper supports this reading: after decomposing each Trotter step into one- and two-qubit gates, it discards every gate whose ``angle magnitude'' lies below the cutoff (Supplemental Material of Ref.~\cite{Cadavid2025}, text following Fig.~S1 in arXiv:2405.13898v1). The two papers thus suggest different conventions. The modulus in Eq.~(7) plays no role here: in our folded circuits at $N = 433$ and $10\,000$ shots, no angle $|a|$ exceeds $0.35$. Throughout, $\thc$ denotes the threshold for $|a|$. We report both conventions: $\thc = 0.06$ (amplitude) and $0.03$ (halved) at $N = 433$; $\thc = 0.13$ (amplitude), $0.065$ (halved), and $0.06$ (amplitude) at $N = 156$. The last value is also the cutoff of the method comparison in Fig.~3 of Ref.~\cite{Romero2025}.

\paragraph*{Classical null samplers.}
The two EDAs take the place of the circuit in the same loop, with the same elite fraction, bias update, and signed last iteration. They differ in what they receive from the previous iteration. The product-state EDA receives only the bias field, like the circuit. The triplet FDA also receives the elite bitstrings, from which it estimates its correlations. Neither EDA uses the two- and three-body couplings directly; these enter only through the energies that select the elite, whereas in the circuit they also enter through $O_1$.
(i)~The \emph{product-state EDA} removes all entangling gates. It samples each spin independently from the single-qubit marginal $p^+_j = \cos^2(\theta_{\mathrm{eff},j}/2)$ of the remaining single-qubit rotations. Here $\theta_{\mathrm{eff},j} = \theta_j + 2a_j$ combines the angle $\theta_j$ of the initial state $R_y(\theta_j)|0\rangle$, with $\theta_j \in [0, \pi]$ and $\cos\theta_j = \langle\sigma^z_j\rangle_{\mathrm{init}}$, and the angle $a_j$ of the single-qubit counterdiabatic rotation $\exp(-ia_j\sigma^y_j)$. It is the strict ablation of the gates. Unlike the mean-field approximate optimization algorithm~\cite{MisraSpieldenner2023}, which evolves a product of classical spin vectors under mean-field versions of all terms of the Hamiltonian, it keeps only the single-qubit rotations of the circuit.
(ii)~The \emph{triplet FDA} is a factorized distribution algorithm~\cite{Muehlenbein1999,Larranaga2002} over the three-spin cliques $\{j-1, j, j+1\}$ of Eq.~\eqref{eq:hf}. It draws the spins one after another along the chain, each conditionally on its two predecessors. The conditional probabilities are estimated from the elite of the previous iteration. Let $n_{\mathrm{el}}(s_{j-1}, s_j)$ be the number of elite samples with these values of spins $j-1$ and $j$, and $n_{\mathrm{el}}(s_{j-1}, s_j, +)$ the number among them with $s_{j+1} = +1$. Their ratio is smoothed toward the single-spin marginal: $P(s_{j+1}=+1 \mid s_{j-1}, s_j) = [n_{\mathrm{el}}(s_{j-1}, s_j, +) + \alpha_0 p^+_{j+1}]/[n_{\mathrm{el}}(s_{j-1}, s_j) + \alpha_0]$. Here $\alpha_0 = 2$ (set once, not tuned) is the prior weight, and $p^+_{j+1}$ is the same single-qubit marginal as in~(i); a context without elite samples gives $P = p^+_{j+1}$. The first spin is drawn from $p^+_1$ and the second conditionally on the first, with the analogous smoothed pair estimate. In the first iteration, which has no previous elite, the triplet FDA samples like the product-state EDA. The triplet FDA is the classical competitor matched to the cliques of the problem. It prepares no quantum state; it samples from a classically correlated distribution.
(iii)~As a coupling-aware control, we run the \texttt{BF-Null} subsolver of Ref.~\cite{Farre2025dwave} (Alg.~1 there) in the same loop. Each read starts from a uniformly random configuration and passes once through the spins in a fixed order, flipping a spin whenever the flip lowers $H_f(s) - \gamma\sum_j h^b_j s_j$. We use $\gamma = 2$, the value of the $156$-spin comparison in Ref.~\cite{Farre2025dwave}. \texttt{BF-Null} thus uses the couplings but none of the counterdiabatic rotations. Our loop differs from the comparison in Ref.~\cite{Farre2025dwave} in two respects: the elite fraction is $1\,\%$ instead of $2\,\%$, and we keep the signed eleventh iteration for all samplers, whereas Ref.~\cite{Farre2025dwave} reports the tenth iteration. Since $\DS$ takes the best sample over all iterations, the additional iteration cannot raise the $\DS$ of \texttt{BF-Null}. We added this control after the campaign (Sec.~\ref{sec:null}).
(iv)~The \emph{thermal sampler} also uses the couplings and, like the circuit, receives only the bias field. It draws from
\begin{equation}
p(s) \propto e^{-\beta H_f(s)} \prod_{j} p_{\mathrm{init}}(s_j),
\label{eq:thermal}
\end{equation}
where $p_{\mathrm{init}}(s_j)$ is the measurement distribution of spin $j$ in the initial state of the iteration, with mean $\langle\sigma^z_j\rangle_{\mathrm{init}}$. It contains no counterdiabatic rotation, not even a single-qubit one. On a chain of treewidth two, transfer matrices draw exact samples from Eq.~\eqref{eq:thermal} at a cost of $\mathcal{O}(N)$ per sample. Since $p_{\mathrm{init}}(s_j) \propto \exp[\operatorname{arsinh}(h^b_j)\, s_j]$, Eq.~\eqref{eq:thermal} is the Gibbs distribution of $H_f(s) - \beta^{-1}\sum_j \operatorname{arsinh}(h^b_j)\, s_j$, a cost function shifted by the bias, like the one that \texttt{BF-Null} descends greedily.

The only parameter is the inverse temperature $\beta$. For $\beta \to \infty$ the sampler would return the ground state, so $\beta$ must not be chosen freely. We match it to the circuit for each instance and cutoff in the first iteration, where $h^b = 0$: a root search solves $-\partial_\beta \ln Z(\beta) = \bar E_1$, where $Z(\beta)$ is the partition function of $H_f$ from the transfer matrices and $\bar E_1$ the mean energy of the $10\,000$ samples that the circuit draws in its first iteration. We then use the same $\beta$ in all iterations and at all budgets.

Two features of this control could favor it. With a fixed $\beta$, its mean energy may fall below that of the circuit in later iterations, because $\alpha_1$ depends on the bias field and $\beta$ does not. And exact sampling propagates correlations along the whole chain. We therefore ran two variants at $N = 433$. In the first, $\beta_r$ is matched in every iteration $r$: the exact mean energy of Eq.~\eqref{eq:thermal} with the bias field of the sampler equals the mean energy of the circuit in its iteration~$r$ (same instance, cutoff, budget, and seed). The second is a \emph{local sampler}: it draws a configuration from $\prod_j p_{\mathrm{init}}(s_j)$ and updates each spin once, from left to right, with the heat-bath (Glauber) probabilities of Eq.~\eqref{eq:thermal}. For the matching, its mean energy is estimated from $4\,000$ separate samples. It needs no transfer matrix and does not rely on a small treewidth. We ran it with $\beta$ matched in the first iteration and with $\beta_r$ matched in every iteration.

The two EDAs are gate-free, but they keep the single-qubit part of the counterdiabatic circuit: $p^+_j$ contains the rotation angle $a_j$ and therefore depends on $\thc$. For the product-state EDA, the null test thus removes only the multi-qubit gates; in this paper, the counterdiabatic gates are these multi-qubit rotations. These gates do two things that the EDAs lack: they correlate the spins, and they shift the single-spin probabilities away from $p^+_j$. The triplet FDA restores correlations, but it learns them from the elite. Its structure follows the three-spin cliques of the cost function, not the measurement distribution of the circuit. Section~\ref{sec:null} reports a check of $\alpha_0$.

\section{Exact classical solution}
\label{sec:exact}

This section shows that all three benchmark families are classically easy. Lemma~\ref{lem:tw2} states the structural reason, and Table~\ref{tab:exact} shows its consequences for dynamic programming and for Gurobi.

\begin{table}[tb]
\caption{Exact solution of the one-dimensional benchmark families ($30$ disorder seeds each; the spin glasses are the instances of Sec.~\ref{sec:null}; mean wall-clock time on one core of an Intel Core Ultra 9 285H). tw: treewidth. $E_0$: mean $\pm$ SD. DP: dynamic programming, Lemma~\ref{lem:tw2}(i). McC.: pairwise McCormick linearization only, without the triangle inequalities and triplet facets of Lemma~\ref{lem:tw2}(ii). RLT: level-3 Sherali--Adams linearization (reformulation--linearization technique), Lemma~\ref{lem:tw2}(ii). vars: all variables of the model, i.e., binary spin and pair variables and continuous three-body variables; nodes: branch-and-bound nodes reported by Gurobi. Gurobi 13.0.2 runs with \texttt{MIPGap=0} and a time limit of $15\,\mathrm{s}$, which was never reached; all solvers find the exact optimum on $30/30$ seeds.}
\label{tab:exact}
\begin{ruledtabular}
\begin{tabular}{lccc}
 & NN HUBO & NN HUBO & MW3S \\
 & $N=156$ & $N=433$ & $N=156$ \\
\hline
$\mathrm{tw}$ & 2 & 2 & 2 \\
$E_0$ & $-242.9 \pm 11.3$ & $-684.9 \pm 20.3$ & $-44.2 \pm 1.8$ \\
DP time & $1.2\,\mathrm{ms}$ & $4.6\,\mathrm{ms}$ & $0.9\,\mathrm{ms}$ \\
McC.: vars & 465 & 1296 & 619 \\
McC.: nodes & 1 & 1 & 1 \\
McC.: time & $34\,\mathrm{ms}$ & $83\,\mathrm{ms}$ & $68\,\mathrm{ms}$ \\
RLT: vars/nodes & 619 / 1 & 1727 / 1 & 619 / 1 \\
RLT: time & $106\,\mathrm{ms}$ & $253\,\mathrm{ms}$ & $141\,\mathrm{ms}$ \\
\end{tabular}
\end{ruledtabular}
\end{table}

\begin{lemma}
\label{lem:tw2}
Let $H_f$ be any Hamiltonian of the form of Eq.~\eqref{eq:hf} on $N$ spins. (i)~Its primal interaction graph has treewidth at most two, with equality if any three-body coupling is nonzero. Dynamic programming over the four boundary states $(s_{i-1}, s_i)$ finds a ground state in $8(N-2)$ transitions. (ii)~Consider the linear relaxation of the linearized problem that imposes three sets of constraints on every triplet $C_i = \{i, i+1, i+2\}$: the pairwise linearization constraints, the triangle parity inequalities, and the eight facets of the three-spin marginal polytope (level-3 Sherali--Adams~\cite{Sherali1990,Laurent2003}). Each facet states that one of the eight configurations of the triplet has nonnegative probability [Eq.~\eqref{eq:walsh}]; we call them the \emph{triplet facets}. The first two sets are implied by the third; we list them because the formulation of Table~\ref{tab:exact} contains them. This relaxation is integral. Its optimum equals $E_0$.
\end{lemma}

Part~(i) is the standard bounded-treewidth argument~\cite{Markov2008,Bodlaender2008}. It is equivalent to the zero-temperature transfer-matrix recursion of Ref.~\cite{Gardner1985b}, which Ref.~\cite{Romero2025} cites for the iterative method behind its exact reference energies. Part~(ii) follows because the triplets form a junction tree with two-spin separators. On a junction tree, locally consistent marginals are globally realizable~\cite{Wainwright2008}. Part~(ii) is thus the case $t = 2$ of the result that the level-$(t+1)$ Sherali--Adams relaxation is exact at treewidth $t$ [Theorem~1(a) of Ref.~\cite{Wainwright2004treewidth}], in the form in which the constraints are imposed only on the hyperedges, here the triplets (Sec.~4.3 there). Proofs are in Appendix~\ref{app:proofs}.

Table~\ref{tab:exact} shows the consequences on our instances. Dynamic programming finds the ground state of every instance in less than $10\,\mathrm{ms}$ on one CPU core (mean $0.9$--$4.6\,\mathrm{ms}$). With the RLT formulation of Lemma~\ref{lem:tw2}(ii), the linear relaxation is already exact, and Gurobi certifies optimality at the root node (one branch-and-bound node) on all $90$ instances.

A plain pairwise McCormick linearization (see Ref.~\cite{Anthony2017} for such reformulations), without the triangle inequalities and the triplet facets, is also solved at the root node on all $90$ instances, on average in $34$, $83$, and $68\,\mathrm{ms}$. Its linear relaxation, however, is not exact: on every MW3S instance, its optimum lies below $E_0$ (relative gap $1.1\,\%$ on average, at most $2.2\,\%$). Gurobi nevertheless proves optimality without branching.

These results bear on two earlier statements. First, the quadratization overhead that Ref.~\cite{Romero2025} expects (p.~6) does not occur for these benchmarks. Their structure is not hidden: Ref.~\cite{Romero2025} itself computes its reference energies exactly with an iterative method and notes ``the ease with which this and related models can be simulated using tensor networks.'' Second, Farr\'e et al.~\cite{Farre2025dwave} showed the same exact solvability for one instance with a tree-decomposition solver. Lemma~\ref{lem:tw2} extends it to all one-dimensional families and to the commercial MILP route. For related Ising models with cubic terms on heavy-hex graphs, with up to $156$ variables, simulated annealing and Gurobi have likewise been reported to solve instances within seconds or faster~\cite{Pelofske2026}.

Exact solvability does not by itself rule out that \texttt{BF-DCQO} is a useful heuristic. It does mean that these instances cannot demonstrate an advantage over classical computation, since no heuristic beats an exact millisecond solver on solution quality.

\section{In-loop null test}
\label{sec:null}

This section answers the second research question. We first state the analysis plan and then compare the circuit with the product-state EDA and with the triplet FDA. We then show how the result depends on the shot budget, discuss the cost of a sample, and report further checks: the number of iterations, the prior weight of the triplet FDA, the coupling-aware controls \texttt{BF-Null} and thermal sampler with its variants, and the public instance.

\paragraph*{Analysis plan.}
The primary comparison is the circuit versus the triplet FDA at $N = 433$ with $n_{\mathrm{shots}} = 10\,000$. It is carried out under the amplitude convention (P1, $\thc = 0.06$) and under the halved convention (P2, $\thc = 0.03$). The endpoint is the paired difference in $\DS$ over seeds $s = 0,\dots,29$. We use a two-sided Wilcoxon signed-rank test with Holm correction over P1 and P2 at $\alpha = 0.05$. We report the mean difference with a paired percentile bootstrap $95\,\%$ confidence interval ($10\,000$ resamples of the seed differences).

All other comparisons form a secondary family with its own Holm correction: the shot-budget sweep $n_{\mathrm{shots}} \in \{1\,000, 2\,500, 5\,000, 10\,000, 20\,000\}$ at $N = 433$, $N = 156$ at three cutoffs and two budgets, and unfolded circuits at $N = 433$. The primary and secondary comparisons were fixed before the $30$-seed runs started; the secondary family comprises $32$ tests. All other comparisons and checks were added after the campaign. Unless stated otherwise, $p$ values are Holm-adjusted within their family.

The plan was written after a five-seed pilot run of the same code, whose results were known at that time. In the pilot, the circuit had a higher last-iteration $\AR$ than the triplet FDA on all five seeds under the halved convention at $10\,000$ shots, while $\DS$ showed no clear difference (circuit lower on $3$ of $5$ seeds); under the amplitude convention, both quantities favored the triplet FDA on average. Seeds $0$--$4$ of the campaign reproduce all $60$ pilot runs bit for bit and are part of the $30$ seeds; without them, the primary results are unchanged (Sec.~\ref{sec:discussion}). The simulation, sampler, and analysis code was written with the help of large language models (see the AI Use Disclosure); all reported numbers are produced by the archived scripts.

\paragraph*{Gates versus product state.}
The counterdiabatic gates help. The circuit has a lower $\DS$ than the product-state EDA in all $16$ secondary comparisons (both sizes, all cutoffs and budgets). It is better on $28$ to $30$ of $30$ seeds each, with Holm-adjusted $p < 10^{-7}$. At the published budget of $10\,000$ shots, the gates reduce $\DS$ four- to sevenfold (Table~\ref{tab:product}). The exception is the coarsest cutoff, $\thc = 0.13$ at $N = 156$, where the factor is $1.7$.

\begin{table}[htb]
\caption{Mean $\DS$ over $30$ seeds at $n_{\mathrm{shots}} = 10\,000$ without (product-state EDA) and with the multi-qubit gates (circuit), for the settings discussed in the text.}
\label{tab:product}
\begin{ruledtabular}
\begin{tabular}{llcc}
 & $\thc$ & product-state EDA & circuit \\
\hline
$N = 156$ & $0.06$ & $0.0932$ & $0.0143$ \\
 & $0.13$ & $0.1026$ & $0.0592$ \\
$N = 433$ & $0.06$ & $0.1715$ & $0.0419$ \\
 & $0.03$ & $0.1855$ & $0.0251$ \\
\end{tabular}
\end{ruledtabular}
\end{table}

Removing the multi-qubit gates therefore raises the residual error several-fold. The comparison is between complete runs of the loop: a different sample in one iteration changes the bias of the next, so the factor measures the effect of the gates on the whole loop, not on a single circuit. It also does not tell which property of the circuit causes the effect: its entanglement, its changed single-spin probabilities, or the correlations between spins. The circuit state is in any case weakly entangled. At $N = 433$, the von Neumann entropy (base 2), averaged over $33$ equally spaced cuts of the chain, is about $0.45$ bits ($\thc = 0.06$) or $0.50$ bits ($\thc = 0.03$) in the first iteration. It decreases in the following iterations and falls below $0.002$ bits in the last iteration with the signed bias (mean over seeds $0$--$4$).

\begin{table}[htb]
\caption{Primary comparison at $N = 433$ and $n_{\mathrm{shots}} = 10\,000$ ($30$ paired seeds; $\DS$ as mean $\pm$ SD). $\Delta\DS$: mean paired difference, circuit minus triplet FDA, with paired percentile bootstrap $95\,\%$ CI. $p$: two-sided Wilcoxon signed-rank test, Holm-adjusted over P1 and P2. Last row: seeds on which the circuit has the lower $\DS$.}
\label{tab:primary}
\begin{ruledtabular}
\begin{tabular}{lcc}
 & P1 (amplitude) & P2 (halved) \\
 & $\thc = 0.06$ & $\thc = 0.03$ \\
\hline
$\DS$, circuit & $0.0419 \pm 0.0113$ & $0.0251 \pm 0.0059$ \\
$\DS$, triplet FDA & $0.0268 \pm 0.0057$ & $0.0245 \pm 0.0049$ \\
$\Delta\DS$ & $+0.0151$ & $+0.0006$ \\
$95\,\%$ CI & [$0.0111$, $0.0191$] & [$-0.0019$, $0.0032$] \\
$p$ & $5.1 \times 10^{-7}$ & $0.63$ \\
circuit better & $3/30$ & $15/30$ \\
\end{tabular}
\end{ruledtabular}
\end{table}

\paragraph*{Gates versus triplet FDA.}
The primary comparisons give a split result (Table~\ref{tab:primary}). Under the amplitude convention (P1), the triplet FDA has the lower residual error, and the circuit is better on only $3$ of $30$ seeds (Holm-adjusted $p = 5.1 \times 10^{-7}$). Under the halved convention (P2), there is no detectable difference ($p = 0.63$, $15$ of $30$ seeds). In the secondary family, the unfolded circuit is worse than the triplet FDA at $10\,000$ shots under both conventions ($\Delta\DS = +0.0236$ and $+0.0036$; Holm-adjusted $p < 10^{-7}$ and $p = 0.017$).

The decision rule we wrote down in advance did not cover this case. It covered three outcomes: both null, both significant in the same direction, and significant in opposite directions. The observed case, one significant and one null, was not among them. We therefore state it as observed: at $10\,000$ shots and $N = 433$, a gate-free sampler has a lower $\DS$ than the circuit under one convention, and no difference is detectable under the other. A non-significant test does not establish equivalence, and an equivalence claim would require a margin fixed in advance. The $95\,\%$ confidence interval of P2, $[-0.0019, 0.0032]$, excludes advantages of the triplet FDA larger than $0.0032$ and advantages of the circuit larger than $0.0019$.

The primary result thus depends on a convention that Ref.~\cite{Romero2025} does not fix unambiguously. Under the halved convention, our circuit ($\DS = 0.0251$, $\AR = 0.954$) is close to the published MPS result in iteration~$11$ ($\DS = 0.023$, $\AR = 0.949$; Table~1 of Ref.~\cite{Romero2025}), which was obtained on a different disorder realization; both published values lie within one standard deviation of our seed distribution. The convention that comes closer to the published $\DS$ and $\AR$ is therefore the one under which the two samplers do not differ in $\DS$. The amplitude convention, in turn, is the literal form of Eq.~(7) of Ref.~\cite{Romero2025} and comes closer to the published gate counts (Table~\ref{tab:cz}).

Our $\DS$ and the published one refer to the same iteration. In both, the residual error drops sharply in the signed last iteration: from $0.068$ to $0.023$ in Table~1 of Ref.~\cite{Romero2025}, and from $0.075$ to $0.025$ for our circuit. A rerun of P1 and P2 that records every iteration reproduces all $180$ runs bit for bit. In every run, the best sample of each method comes from the last iteration, so our $\DS$ is the residual error of iteration~$11$, as in Table~1 of Ref.~\cite{Romero2025}. For the circuit, this last iteration acts mainly as a rounding step. In all $60$ circuit runs of P1 and P2, the best sample differs in only one to five of the $433$ spins from the sign pattern of the last bias field. This sign pattern alone has a mean $\DS$ of $0.050$ (P1) and $0.034$ (P2), compared with $0.042$ and $0.025$ for the best sample. A distance of this size is what the initial state alone produces: with $\kappa = 5$, each spin deviates from the sign of its bias with probability $(1 - 5/\sqrt{26})/2 \approx 0.0097$, i.e., $4.2$ of $433$ spins on average. The triplet FDA behaves differently. Its last iteration also draws on the correlations of the elite, and its best sample differs from its own sign pattern in $16$ to $47$ spins.

All tests use $\DS$, the pre-specified endpoint; we did not test $\AR$ formally. The last-iteration $\AR$ ranks the two methods differently from $\DS$ in three settings, all at $N = 433$ under the halved convention:
\begin{itemize}
\item at $10\,000$ shots, the circuit has the higher mean $\AR$ ($0.954 \pm 0.009$ versus $0.931 \pm 0.006$);
\item at $20\,000$ shots, the two are close ($0.957$ versus $0.954$);
\item the unfolded circuit at $10\,000$ shots also has the higher mean $\AR$ ($0.951$ versus $0.931$), although its $\DS$ is worse (see above).
\end{itemize}
In every other setting, $\AR$ ranks the two methods as $\DS$ does; in P1, for example, the mean $\AR$ of the two methods hardly differs ($0.925$ versus $0.927$; circuit higher on $14$ of $30$ seeds). For the halved convention at the published budget, these are two separate statements. In $\DS$, which scores the best sample over eleven iterations, no difference is detectable. In the mean $\AR$ of the last iteration, a descriptive quantity, the circuit is higher.

At $N = 156$, the triplet FDA has the lower $\DS$ in all six settings ($\thc \in \{0.13, 0.065, 0.06\}$, $n_{\mathrm{shots}} \in \{2\,500, 10\,000\}$). The difference is $0.012$ to $0.069$; the circuit is better on at most $5$ of $30$ seeds, and Holm-adjusted $p \le 5 \times 10^{-5}$. With $10\,000$ shots, the triplet FDA reaches $\DS \le 2.3 \times 10^{-4}$ and finds the exact ground state on $23$ to $25$ of $30$ seeds. The circuit stays at $\DS = 0.0143$--$0.0592$.

\paragraph*{Shot budget.}
Figure~\ref{fig:budget} shows why the result at $N = 433$ depends on the budget. Under both conventions, the circuit is better at $1\,000$, $2\,500$, and $5\,000$ shots per iteration ($27$ to $30$ of $30$ seeds; Holm-adjusted $p < 10^{-5}$). The triplet FDA is better at $20\,000$ shots (circuit better on at most $1$ of $30$ seeds; $p < 10^{-7}$). Under the amplitude convention, the triplet FDA is already better at $10\,000$ shots (P1), so the crossover lies between $5\,000$ and $10\,000$ shots per iteration. Under the halved convention, it lies close to $10\,000$ (P2).

The two methods respond differently to more shots. The $\DS$ of the circuit levels off above $5\,000$ shots ($0.0414 \to 0.0374$ under the amplitude convention). The $\DS$ of the triplet FDA keeps falling roughly as $1/n_{\mathrm{shots}}$ from $2\,500$ shots on ($0.1044 \to 0.0127$). A plausible reading, which we have not tested separately, is the following. The FDA must estimate $431$ conditional triplet tables from $n_{\mathrm{el}} = 0.01\,n_{\mathrm{shots}}$ elite samples per iteration ($10$ at $1\,000$ shots). Small budgets therefore leave the tables dominated by the single-spin prior.

\paragraph*{Number of iterations.}
These crossovers refer to the eleven iterations of the protocol, and the triplet FDA has not converged by then. Under the halved convention at $10\,000$ shots, its mean $\DS$ falls from $0.069$ to $0.046$ and $0.024$ in the last three iterations. The circuit has settled before the signed step ($0.077$ and $0.075$ in iterations~$9$ and~$10$). We therefore reran both methods with $22$ iterations at $N = 433$ (Table~\ref{tab:iterations}; four tests with their own Holm correction). In these runs, the signed step is iteration~$22$ and uses the elite of iteration~$21$. With $5\,000$ shots per iteration, which is the published total of $110\,000$ samples, the triplet FDA is better under both conventions, on $30$ and $28$ of $30$ seeds ($p < 10^{-7}$). The null result of P2 therefore holds for the published split into eleven iterations, not for the total number of samples. With $2\,500$ shots per iteration, the circuit is better under the halved convention ($27$ of $30$ seeds, $p = 6.3\times10^{-7}$), and no difference is detectable under the amplitude convention ($p = 0.088$).

\begin{table}[htb]
\caption{Runs with $22$ iterations at $N = 433$: mean $\DS$ over $30$ seeds of the triplet FDA ($\alpha_0 = 2$) and of the circuit. Not part of the pre-specified analysis.}
\label{tab:iterations}
\begin{ruledtabular}
\begin{tabular}{lcccc}
 & \multicolumn{2}{c}{amplitude, $\thc = 0.06$} & \multicolumn{2}{c}{halved, $\thc = 0.03$} \\
$n_{\mathrm{shots}}$ & FDA & circuit & FDA & circuit \\
\hline
$2\,500$ & $0.0351$ & $0.0376$ & $0.0324$ & $0.0186$ \\
$5\,000$ & $0.0096$ & $0.0306$ & $0.0078$ & $0.0160$ \\
\end{tabular}
\end{ruledtabular}
\end{table}

\paragraph*{Cost of a sample.}
All comparisons hold the number of samples per iteration fixed. On this axis, the circuit is clearly more sample-efficient than the triplet FDA up to $5\,000$ shots per iteration, but not more than the thermal sampler (see below). Equal samples are not equal costs, however. The triplet FDA can trade computation for samples, and Fig.~\ref{fig:budget} shows that more samples keep lowering its residual error. In our unoptimized Python implementation, a complete eleven-iteration triplet-FDA run at $N = 433$ with $10\,000$ shots takes about $11\,\mathrm{s}$, or about $0.1\,\mathrm{ms}$ per sample including the table updates. The MPS simulation of the circuit takes about $570\,\mathrm{s}$ on the same machine (Intel Core Ultra 9 285H); both times were measured with up to $14$ runs in parallel, unlike the single-solver times of Table~\ref{tab:exact}. We do not compare with hardware shot times. Whether the sample efficiency of the circuit relative to the triplet FDA matters in practice therefore depends on the cost of a hardware shot relative to a classical sample, which our study does not measure.

\begin{table}[htb]
\caption{Check of the prior weight at $N = 433$: mean $\DS$ over $30$ seeds of the triplet FDA with three values of $\alpha_0$ and of the circuit. The pre-specified analysis uses $\alpha_0 = 2$ only.}
\label{tab:alpha0}
\begin{ruledtabular}
\begin{tabular}{llcccc}
 & & \multicolumn{3}{c}{triplet FDA, $\alpha_0 =$} & \\
$\thc$ & $n_{\mathrm{shots}}$ & $0.5$ & $2$ & $8$ & circuit \\
\hline
$0.06$ & $2\,500$ & $0.0658$ & $0.1044$ & $0.1743$ & $0.0514$ \\
 & $10\,000$ & $0.0140$ & $0.0268$ & $0.0708$ & $0.0419$ \\
$0.03$ & $2\,500$ & $0.0578$ & $0.0977$ & $0.1608$ & $0.0302$ \\
 & $10\,000$ & $0.0133$ & $0.0245$ & $0.0673$ & $0.0251$ \\
\end{tabular}
\end{ruledtabular}
\end{table}

\paragraph*{Prior weight of the triplet FDA.}
The prior weight $\alpha_0 = 2$ was fixed before the campaign and not tuned. After the campaign, we reran the triplet FDA at $N = 433$ with $\alpha_0 \in \{0.5, 8\}$ ($2\,500$ and $10\,000$ shots, both conventions, the same $30$ seeds). The weight matters (Table~\ref{tab:alpha0}). A weaker prior ($\alpha_0 = 0.5$) roughly halves the residual error of the FDA at $10\,000$ shots. At $10\,000$ shots, the FDA is then better than the circuit on $30$ and $28$ of $30$ seeds. This holds also under the halved convention, where the pre-specified comparison found no difference. At $2\,500$ shots, the circuit stays better under both conventions. A stronger prior ($\alpha_0 = 8$) makes the FDA worse everywhere.

This check selects among three values on the same seeds and is not part of the pre-specified analysis; it is optimistic for the FDA. It is a sensitivity result, not an independent confirmation. It shows, however, that the pre-specified $\alpha_0 = 2$ is not tuned in favor of the triplet FDA. With a weaker prior, the crossover lies below the published budget under both conventions; under the amplitude convention it already did with $\alpha_0 = 2$.

\paragraph*{Gates versus \texttt{BF-Null}.}
The two EDAs receive the couplings only through the selection of the elite. As a control that uses them directly, we ran \texttt{BF-Null} [Sec.~\ref{sec:setting}, sampler~(iii)] in our loop on the campaign instances, at all budgets of the campaign and with $\gamma = 2$ fixed before the runs. Its comparisons with the circuit form a separate family of $16$ tests with its own Holm correction. At $N = 433$, \texttt{BF-Null} reaches only $\DS = 0.132$--$0.142$, and more shots do not improve it; we did not investigate why. The circuit is better at every budget and under both conventions, on $29$ or $30$ of $30$ seeds (Holm-adjusted $p < 10^{-7}$). At $N = 156$, where \texttt{BF-Null} reaches $\DS = 0.054$ ($2\,500$ shots) and $0.053$ ($10\,000$ shots), the result depends on the cutoff. At $\thc = 0.065$ and $0.06$, the circuit is better on $27$ to $29$ of $30$ seeds ($p < 10^{-6}$). At the coarsest cutoff, $\thc = 0.13$, which is the cutoff of the hardware run, \texttt{BF-Null} is better at $2\,500$ shots (circuit better on $7$ of $30$ seeds, $p = 2.0\times10^{-4}$), and no difference is detectable at $10\,000$ shots ($p = 0.16$). The triplet FDA has a lower $\DS$ than \texttt{BF-Null} on at least $29$ of $30$ seeds in every setting except $N = 433$ with $1\,000$ shots, where \texttt{BF-Null} is better on all $30$ seeds.

Ref.~\cite{Farre2025dwave} found the energy distribution of \texttt{BF-Null} in the tenth iteration similar to that of \texttt{BF-DCQO} on the public instance. Its \texttt{BF-DCQO} data, however, come from the method comparison in Fig.~3 of Ref.~\cite{Romero2025}, not from the hardware run of Table~2 there: the tenth iteration ran on \texttt{ibm\_fez} at $\theta_{\mathrm{pub}} = 0.06$, after noiseless MPS simulations of the previous iterations. At $\thc = 0.06$, our noiseless circuit is better than \texttt{BF-Null}, on our instances and, in the mean, on the public instance ($\DS = 0.018$ against $0.051$; see below). The two comparisons differ in two respects: the tenth iteration there ran on hardware, and Ref.~\cite{Farre2025dwave} compares energy distributions, whereas $\DS$ measures the best sample.

\begin{table}[htb]
\caption{Comparison of the circuit with the thermal sampler [Eq.~\eqref{eq:thermal}]: mean $\DS$ over $30$ seeds. The inverse temperature is matched to the mean energy of the circuit in iteration~$1$; $\beta$ is its mean over the seeds. Last column: seeds on which the circuit has the lower $\DS$.}
\label{tab:thermal}
\begin{ruledtabular}
\begin{tabular}{lcccc}
$\thc$ ($\beta$) & $n_{\mathrm{shots}}$ & circuit & thermal & circuit better \\
\hline
\multicolumn{5}{l}{$N = 433$} \\
$0.06$ ($0.24$) & $1\,000$ & $0.0892$ & $0.0318$ & $0/30$ \\
 & $2\,500$ & $0.0514$ & $0.0204$ & $0/30$ \\
 & $5\,000$ & $0.0414$ & $0.0173$ & $0/30$ \\
 & $10\,000$ & $0.0419$ & $0.0149$ & $0/30$ \\
 & $20\,000$ & $0.0374$ & $0.0161$ & $0/30$ \\
$0.03$ ($0.26$) & $1\,000$ & $0.0482$ & $0.0284$ & $1/30$ \\
 & $2\,500$ & $0.0302$ & $0.0179$ & $2/30$ \\
 & $5\,000$ & $0.0260$ & $0.0140$ & $1/30$ \\
 & $10\,000$ & $0.0251$ & $0.0132$ & $1/30$ \\
 & $20\,000$ & $0.0229$ & $0.0123$ & $1/30$ \\
\hline
\multicolumn{5}{l}{$N = 156$} \\
$0.13$ ($0.13$) & $2\,500$ & $0.0811$ & $0.0334$ & $0/30$ \\
 & $10\,000$ & $0.0592$ & $0.0211$ & $0/30$ \\
$0.065$ ($0.24$) & $2\,500$ & $0.0230$ & $0.0126$ & $6/30$ \\
 & $10\,000$ & $0.0157$ & $0.0072$ & $2/30$ \\
$0.06$ ($0.25$) & $2\,500$ & $0.0224$ & $0.0098$ & $2/30$ \\
 & $10\,000$ & $0.0143$ & $0.0063$ & $3/30$ \\
\end{tabular}
\end{ruledtabular}
\end{table}

\paragraph*{Gates versus thermal sampler.}
\texttt{BF-Null} is a deliberately weak solver. The thermal sampler [Sec.~\ref{sec:setting}, sampler~(iv)] is a stronger control: it knows the couplings, receives the same feedback as the circuit, and starts at the same mean energy. We ran it for every size, cutoff, and budget of the campaign. When we fixed these settings, exploratory runs on the same instances had already shown the direction of the result. The $16$ comparisons with the circuit form a family with its own Holm correction. The thermal sampler has the lower $\DS$ in all of them (Table~\ref{tab:thermal}). At $N = 433$, the circuit is better on at most $2$ of $30$ seeds (Holm-adjusted $p < 10^{-6}$), also at $1\,000$ shots, where it is far better than the triplet FDA. At $N = 156$, it is better on at most $6$ of $30$ seeds ($p \le 1.9\times10^{-4}$).

Its $\DS$ decreases with the budget except under the amplitude convention from $10\,000$ to $20\,000$ shots ($0.0149$ and $0.0161$). This increase is not significant (unadjusted $p = 0.12$).

The result depends on the matched temperature, as it must. At $N = 433$ with $1\,000$ and $10\,000$ shots, we scaled $\beta$ by a common factor (descriptive, not tested). With $0.75\,\beta$, the thermal sampler stays ahead under the amplitude convention (circuit better on $1$ and $2$ of $30$ seeds), and no clear difference remains under the halved one ($11$ and $13$ of $30$). With $0.5\,\beta$, the circuit has the lower mean $\DS$ in all four settings. With $1.25\,\beta$, the thermal sampler is better on all seeds.

The thermal sampler does not always beat the triplet FDA. At $N = 433$, it is better on $28$ to $30$ of $30$ seeds up to $10\,000$ shots, but only on $9$ (amplitude) and $17$ (halved) at $20\,000$. At $N = 156$ with $10\,000$ shots, the FDA has the lower mean $\DS$ at every cutoff.

\begin{table}[htb]
\caption{Variants of the thermal sampler at $N = 433$: mean $\DS$ over $30$ seeds and, in parentheses, number of seeds on which the circuit has the lower $\DS$. ``Every'': $\beta_r$ matched to the mean energy of the circuit in every iteration; ``first'': $\beta$ matched in iteration~$1$ only. Local: one heat-bath sweep per sample.}
\label{tab:matched}
\begin{ruledtabular}
\begin{tabular}{llcccc}
 & & & thermal & local & local \\
$\thc$ & $n_{\mathrm{shots}}$ & circuit & every & first & every \\
\hline
$0.06$ & $1\,000$ & $0.0892$ & $0.0530$ ($0$) & $0.0458$ ($0$) & $0.0643$ ($1$) \\
 & $10\,000$ & $0.0419$ & $0.0251$ ($3$) & $0.0268$ ($1$) & $0.0320$ ($6$) \\
$0.03$ & $1\,000$ & $0.0482$ & $0.0375$ ($6$) & $0.0433$ ($10$) & $0.0459$ ($12$) \\
 & $10\,000$ & $0.0251$ & $0.0177$ ($5$) & $0.0268$ ($16$) & $0.0264$ ($15$) \\
\end{tabular}
\end{ruledtabular}
\end{table}

\paragraph*{Energy matched in every iteration, and a local sampler.}
With $\beta$ fixed, the thermal sampler indeed runs ahead of the circuit: at $\thc = 0.06$ and $10\,000$ shots, its mean $\AR$ is $0.614$ in iteration~$2$ and $0.973$ in iteration~$11$, compared with $0.556$ and $0.925$. We therefore ran the variants of Sec.~\ref{sec:setting} at $N = 433$ with $1\,000$ and $10\,000$ shots. The variants, the $12$ comparisons with the circuit (one family with its own Holm correction), and the rule to report every outcome were fixed before these runs. Table~\ref{tab:matched} shows the result.

Matching the energy in every iteration costs the thermal sampler part of its lead, but not all of it. It still has the lower $\DS$ in all four settings; the circuit is better on at most $6$ of $30$ seeds (Holm-adjusted $p \le 1.8\times10^{-4}$). The lower energy in later iterations thus explains part of the difference, not all of it.

For the local sampler, the result depends on the cutoff convention. Under the amplitude convention, it is better than the circuit with either matching ($p \le 3.6\times10^{-5}$). Under the halved convention, no difference is detectable in any of the four comparisons ($p \ge 0.051$). The circuit is thus not significantly better than any of the three variants in any setting. As above, this does not establish equivalence.

The energies match in iterations~$1$ to~$10$, apart from the exceptions named below. In the signed last iteration, the initial product state often already has a lower mean energy than the circuit; we then set $\beta_r = 0$, so that the sampler draws from the initial state alone. For the thermal sampler, this happens on $30$ and $23$ of $30$ seeds under the amplitude convention ($1\,000$ and $10\,000$ shots) and on $9$ and $5$ under the halved one. In these runs, the couplings act only through the bias built up in iterations~$1$ to~$10$. Under the halved convention, the local sampler conversely cannot reach the energy of the circuit on some seeds (at most $9$ of $30$ in an iteration); we then use the largest value of the search interval, $\beta_r = 5$, a case that the plan had not foreseen.

\paragraph*{Public instance.}
The $156$-spin instance of the hardware run of Ref.~\cite{Romero2025} has been made public by Ref.~\cite{Farre2025dwave}. Dynamic programming reproduces the ground-state energy given there, $E_0 = -236.18096$, to within $3.3\times10^{-6}$. On this instance, we ran the circuit, the two EDAs, and \texttt{BF-Null} with $10\,000$ shots and $30$ sampler seeds, at the three cutoffs of the $N = 156$ campaign. The six comparisons of the circuit with the two EDAs form a separate family with its own Holm correction. All tests on this instance measure only the variation between sampler runs; they allow no conclusion about other instances. The triplet FDA is better than the circuit on all $30$ seeds at every cutoff (Holm-adjusted $p = 1.1\times10^{-8}$); Table~\ref{tab:public} lists how often it finds the exact ground state. The circuit is better than the product-state EDA on $29$ or $30$ of $30$ seeds; \texttt{BF-Null} reaches $\DS = 0.051 \pm 0.010$. The pairing by sampler seed is only nominal on a single instance; unpaired Mann--Whitney tests agree for all six comparisons (Holm-adjusted $p \le 1.1\times10^{-9}$). The thermal sampler, matched to the circuit on this instance, reaches $\DS = 0.015$, $0.0078$, and $0.0066$ at $\thc = 0.13$, $0.065$, and $0.06$; the circuit is better on at most $1$ of $30$ seeds (three tests, Holm-adjusted $p < 10^{-8}$).

\begin{table}[htb]
\caption{Runs on the public instance ($10\,000$ shots, $30$ sampler seeds): mean $\DS$ of the circuit ($\pm$ SD) and of the triplet FDA, and number of seeds on which the triplet FDA finds the exact ground state.}
\label{tab:public}
\begin{ruledtabular}
\begin{tabular}{lccc}
$\thc$ & $\DS$, circuit & $\DS$, triplet FDA & FDA exact \\
\hline
$0.13$ & $0.043 \pm 0.015$ & $1.9\times10^{-5}$ & $29/30$ \\
$0.065$ & $0.021 \pm 0.006$ & $4.6\times10^{-4}$ & $22/30$ \\
$0.06$ & $0.018 \pm 0.004$ & $1.1\times10^{-4}$ & $28/30$ \\
\end{tabular}
\end{ruledtabular}
\end{table}

For comparison, the hardware run of Ref.~\cite{Romero2025} at $\theta_{\mathrm{pub}} = 0.13$ reports $\DS = 0.038$ and $\AR = 0.815$ in the last iteration (Table~2 there). Our noiseless circuit gives $\AR = 0.902 \pm 0.023$ and an uncompiled gate count of $284 \to 0$, against the published $477 \to 13$. The hardware run includes noise, qubit routing, and compilation, none of which enter our noiseless simulation of the uncompiled circuit, so this comparison is descriptive.

\section{Sensitivity of the re-implementation}
\label{sec:sensitivity}

We cannot compare our circuits with those of Ref.~\cite{Romero2025} directly, because three details differ or are open:
\begin{itemize}
\item[(i)] Ref.~\cite{Romero2025} does not fix the cutoff convention (Sec.~\ref{sec:setting}).
\item[(ii)] It does not fix whether the cutoff acts on each Trotter step or on the folded step. It states that with $n_{\mathrm{trot}} = 3$ ``one effective Trotter step is implemented,'' which suggests folding. It formulates the cutoff, however, for the terms of its Eq.~(7), which belong to individual steps.
\item[(iii)] It does fix the time points of the Trotter steps, but our code differs: we evaluate the schedule at the midpoints of the steps, Eq.~(7) of Ref.~\cite{Romero2025} at their end points.
\end{itemize}
This section shows that all three details change which gates survive the cutoff and that none of them reproduces the published gate counts. For all three, we also report the residual error.

Folding matters mainly through the cutoff. All steps have coefficients of the same sign, so a per-step angle is at most the folded angle. The cutoff thus removes more terms from each step of the unfolded circuit than from the folded circuit. Without the cutoff, folding would leave the ideal circuit unchanged: all three steps exponentiate the same operator $O_1$, so $\prod_m \exp(-i\beta_m O_1) = \exp(-i O_1\sum_m\beta_m)$. The implemented circuits differ, however, because each step is decomposed into Pauli rotations that do not commute on overlapping sites; the folded and unfolded products then differ at second order in the $\beta_m$.

In the last iteration, the strong bias $\kappa = 5$ changes the counterdiabatic angles. Within one Trotter step, all angles share the factor $\beta_m$, because only $\alpha_1$ depends on the bias. Asymptotically, $|\alpha_1(\lambda)| = \mathcal{O}(((1-\lambda)\kappa)^{-2})$ at a fixed value $\lambda < 1$ of the annealing schedule (Proposition~\ref{prop:collapse}, proved in Appendix~\ref{app:proofs}). For a large enough $\kappa$, every multi-qubit angle therefore falls below any fixed cutoff, and the last circuit collapses to a product state.

At finite $\kappa$, the proposition does not fix the sign of the change: for a single spin whose bias favors the value disfavored by its field, $|\alpha_1|$ even grows at small $\kappa$. On our instances, the angles shrink, as the drop of the gate counts in Table~\ref{tab:cz} shows. Whether the last circuit collapses at $\kappa = 5$ depends on $\thc$. For its $433$-spin MPS emulation, Ref.~\cite{Romero2025} reports an entanglement entropy close to zero in the last iteration (Fig.~7); its $156$-spin hardware run, at $\theta_{\mathrm{pub}} = 0.13$, keeps $13$ CZ gates (Table~2).

\begin{table}[htb]
\caption{Entangling-gate count in iteration $1 \to$ iteration $11$. Ours: mean over $30$ seeds, $10\,000$ shots, uncompiled CZ count. Published: Ref.~\cite{Romero2025}, compiled CZ count ($N = 156$: \texttt{ibm\_fez}, Table~2; $N = 433$: MPS, Table~1), on different disorder realizations. Our counts are uncompiled (two CZ gates per two-body and four per three-body rotation, without circuit optimization). The two sets of counts are not directly comparable (see text).}
\label{tab:cz}
\begin{ruledtabular}
\begin{tabular}{llcc}
 & $\thc$ (convention) & folded & unfolded \\
\hline
$N = 156$ & $0.13$ (amplitude) & $305 \to 0$ & $183 \to 0$ \\
 & $0.065$ (halved) & $1074 \to 73$ & $901 \to 29$ \\
 & $0.06$ (amplitude) & $1172 \to 107$ & $1006 \to 51$ \\
 & published, $\theta_{\mathrm{pub}} = 0.13$ & \multicolumn{2}{c}{$477 \to 13$} \\
\hline
$N = 433$ & $0.06$ (amplitude) & $3226 \to 290$ & $2764 \to 135$ \\
 & $0.03$ (halved) & $4940 \to 2105$ & $4652 \to 1629$ \\
 & published, $\theta_{\mathrm{pub}} = 0.06$ & \multicolumn{2}{c}{$2275 \to 496$} \\
\end{tabular}
\end{ruledtabular}
\end{table}

No variant in Table~\ref{tab:cz} reproduces the published gate profiles. At $N = 156$ and $\thc = 0.13$, our circuit loses every multi-qubit gate in the last iteration, while the hardware run of Ref.~\cite{Romero2025} keeps $13$. At $N = 433$, the published last-iteration count lies between our two conventions. The published counts come from an optimized decomposition~\cite{Romero2025}, and the hardware counts also include routing, because the chain is not a subgraph of the heavy-hex lattice~\cite{Farre2025dwave}; they are therefore not directly comparable. According to Ref.~\cite{Farre2025dwave}, the authors of Ref.~\cite{Romero2025} reported that their hardware run used long-range SWAP gates, many of which the gate cutoff removed. Evaluating the coefficients at the end points of the Trotter steps does not close the gap either; it lowers the last-iteration counts further (Appendix~\ref{app:endpoints}).

What matters for our conclusions is the residual error. Unfolding raises it: at $N = 156$ with $10\,000$ shots, the unfolded circuit reaches $\DS = 0.0706$, $0.0221$, and $0.0209$ at $\thc = 0.13$, $0.065$, and $0.06$, compared with $0.0592$, $0.0157$, and $0.0143$ folded, while the triplet FDA stays below $2.3 \times 10^{-4}$ in all three cases. These unfolded runs were added after the campaign and are not part of the pre-specified test families. At $N = 433$, the unfolded circuit is also worse than the triplet FDA (Sec.~\ref{sec:null}).

Evaluating the Trotter steps at their end points changes the residual error only slightly. After the campaign, we reran its configurations at $N = 433$ and $10\,000$ shots with end points: folded and unfolded circuit and both EDAs, on the $30$ seeds of the campaign. Every comparison keeps the outcome it has with midpoints (Appendix~\ref{app:endpoints}). Under the halved convention, the folded circuit now has the lower mean $\DS$, but no difference from the triplet FDA is detectable. Thus, at $10\,000$ shots, the circuit does not reach a significantly lower $\DS$ than the triplet FDA in any setting we ran; with midpoints, its mean $\DS$ is never lower. Whether the triplet FDA is better or no difference is detectable depends on the convention and on folding, not on the time points.

\section{Discussion}
\label{sec:discussion}

Inside the loop, the counterdiabatic gates do contribute. At the published budget, they reduce the residual error of the uncorrelated product-state EDA four- to sevenfold, except at the coarsest cutoff. They do not contribute more than a classical sampler that knows the couplings: the thermal sampler, matched in energy to the first iteration of the circuit, has the lower residual error at every size, cutoff, and budget we ran. Against the triplet FDA, which factorizes over the three-spin cliques of the cost function but does not know the couplings, the result has two sides. When shots are scarce, the circuit is clearly more sample-efficient: at $N = 433$ it has the lower residual error at up to $5\,000$ shots per iteration under both conventions. When shots are plentiful, the triplet FDA is better: at $20\,000$ shots at $N = 433$ and at every budget at $N = 156$.

At the published budget, the outcome depends on the cutoff convention. Under the literal amplitude convention, the triplet FDA has the lower residual error (P1). Under the halved convention, which comes closer to the published $\DS$ and $\AR$, no difference in residual error is detectable, which does not establish equivalence. Both outcomes persist with Trotter end points (Sec.~\ref{sec:sensitivity}). Separately, the circuit has the higher mean approximation ratio of the last iteration; we report this descriptively and did not test it. A check with a weaker prior in the triplet FDA places the crossover below the published budget under both conventions, and with the published number of samples split into $22$ iterations, the FDA is better under both (Sec.~\ref{sec:null}). At $N = 433$, neither the circuit nor any of the classical samplers finds the exact ground state in the eleven-iteration runs, on chains that dynamic programming solves in a few milliseconds. The circuit itself is also efficiently simulable on these chains: in every run we checked, its states have bond dimension at most $8$ (Sec.~\ref{sec:setting}).

The thermal sampler tells where the sample efficiency of the circuit comes from. The circuit builds three-spin correlations from the Hamiltonian in every iteration, which helps when few elite samples are available. The thermal sampler also takes its correlations from the Hamiltonian, receives the same feedback, and starts at the same mean energy, but contains no gates; it reaches a lower residual error than the circuit in every setting we ran. At $N = 433$, this remains true when its energy is matched to that of the circuit in every iteration. The advantage of the circuit over the triplet FDA at small budgets can therefore be explained by its access to the couplings, which the FDA does not have, and is no evidence for a benefit specific to quantum gates. The comparison with the triplet FDA also changes two things at once: the circuit receives only the $N$ magnetizations of the elite, the FDA its bitstrings. The FDA has to learn its conditional tables from data, so it starts weak and improves with the number of shots and of iterations.

This control has a limit. Exact thermal sampling is cheap here because the treewidth is two; at low temperature, the same sampler would simply return the ground state. Matching the energy keeps the comparison meaningful, but the matching is a choice, and with a temperature a third higher no clear difference remains under the halved convention (Sec.~\ref{sec:null}). At large treewidth, exact thermal sampling is not available, and approximate samplers would have to take its place. The local sampler is a first example: it makes one heat-bath sweep per sample, which is possible on any interaction graph. At $N = 433$, it is better than the circuit under the amplitude convention, and no difference is detectable under the halved one. We tested it only on chains. Whether a counterdiabatic circuit can beat them at matched energy is the natural next test. For problems with exponentially small gaps, local counterdiabatic expansions have been found to bring negligible gains in the final ground-state fidelity~\cite{Grabarits2026}. Our own evidence is limited to treewidth-two chains with a sampler matched to them. We do not claim that our findings carry over to other instances.

Our results complement the in-loop null test of Farr\'e et al.~\cite{Farre2025dwave} in three respects. First, the exactness results cover all one-dimensional families of Ref.~\cite{Romero2025}, and the null test covers both spin-glass sizes; for these higher-order problems, Ref.~\cite{Farre2025dwave} studies only the $156$-spin hardware instance. Second, they show that a commercial MILP solver certifies optimality at the root node and that its linear relaxation is exact once the formulation uses the triplet structure. Third, the null samplers differ. \texttt{BF-Null} replaces the circuit by a single greedy sweep per sample from a random start, on the cost function shifted by the bias, so it uses the couplings. Our EDAs do not use the couplings directly; instead, they keep the single-qubit counterdiabatic rotations of the circuit, and the product-state EDA differs from it only by the multi-qubit gates. Despite these differences, the two null tests point in the same direction at the published budget. With \texttt{BF-Null}, Ref.~\cite{Farre2025dwave} found a solution quality similar to or better than that of the published \texttt{BF-DCQO} results. With the triplet FDA, we find a lower residual error than with the noiseless circuit, or no detectable difference, and with the thermal sampler a lower one. In our loop, however, \texttt{BF-Null} is weaker than the circuit at $N = 433$. At $N = 156$ and the hardware cutoff, it is better than the circuit at $2\,500$ shots, and no difference is detectable at $10\,000$ shots (Sec.~\ref{sec:null}). The comparison is paired over $30$ seeds against a simulation of the full protocol. In the language of Ref.~\cite{Tuziemski2025limits}, this is a concrete instance of the hybrid null hypothesis.

A claim of quantum advantage on benchmarks of this type would need at least two things. The first is a set of instances of large treewidth, so that exact classical solvers do not apply. The second is an in-loop comparison with a classical sampler that is matched to the interaction structure of the problem and receives the same information as the circuit, including the couplings. On the benchmarks studied here, the circuit does not pass this second test.

\paragraph*{Limitations.}
Apart from the public $156$-spin instance, our instances are different disorder realizations from those of Ref.~\cite{Romero2025}. All quantum results are noiseless MPS simulations of our re-implementation, and Sec.~\ref{sec:sensitivity} shows that this re-implementation does not reproduce the published gate counts. It evaluates the counterdiabatic coefficients at the midpoints of the Trotter steps rather than at their end points. A rerun with end points at $N = 433$ and $10\,000$ shots leaves the outcome of every comparison unchanged (Sec.~\ref{sec:sensitivity}); at $N = 156$, we checked only the gate counts. The product-state ablation measures the effect of removing the multi-qubit gates on the whole loop; it does not identify the mechanism behind that effect. The triplet FDA is matched to one-dimensional cliques. On dense hypergraphs, a chain factorization is not a matched control, and we make no claim there. The triplet FDA does not use the couplings directly, whereas the circuit does. The coupling-aware control \texttt{BF-Null} is, by design, a poor classical solver~\cite{Farre2025dwave}, which we ran with an elite fraction of $1\,\%$ instead of the $2\,\%$ of Ref.~\cite{Farre2025dwave}. The thermal sampler was added after the campaign, with its outcome known from exploratory runs. Its exact sampling relies on the small treewidth. Its temperature is matched to the circuit only in the first iteration; the variants matched in every iteration and the local sampler cover only $N = 433$ and two budgets. A lower mean energy in later iterations explains part of its lead over the circuit; our data do not explain the rest. The null test covers the spin glasses only, not MW3S. Wall-clock times of the MPS simulation are not hardware times and are not compared. The prior weight of the triplet FDA was fixed in advance. The check in Sec.~\ref{sec:null} shows that the position of the crossover depends on it. The $30$ seeds include the five seeds of the pilot run that preceded the analysis plan; without them, the primary results are unchanged (P1: $p = 6.6\times10^{-6}$; P2: $p = 0.52$; Wilcoxon over $25$ seeds, unadjusted). In every run of P1 and P2, the best sample of each method came from the signed last iteration, in which $\kappa$ acts on the circuit through its initial state but on the triplet FDA only through its prior; the residual error thus measures the samples of this one iteration.

\begin{acknowledgments}
This work was supported by the Ministry of Economic Affairs, Labour and Tourism Baden-W\"urttemberg in the frame of the Competence Center Quantum Computing Baden-W\"urttemberg (project no.~KQCBW25).
\end{acknowledgments}

\section*{Data Availability}
The data and code that support the findings of this article are deposited at Zenodo~\cite{Hellstern2026zenodo}. Access to the files is restricted during peer review; they will be made openly available upon publication.

\section*{Conflicts of Interest}
The author declares no conflicts of interest.

\section*{AI Use Disclosure}
Between November and December 2026, Claude Opus 5.5 and Claude Opus 5.6 (Anthropic) were used to generate and debug the Python code for the exact solvers, the samplers, the MPS simulations, and the statistical analysis; to run these scripts; to help derive and check the proofs in Appendix~\ref{app:proofs}; to check the numbers in the text against the result files and the statements attributed to other papers against their text; to keep the laboratory notes; to produce simulated referee reports on drafts, which prompted several of the later checks; and to draft and revise the text, including scientific claims, conclusions, and explanations. Gemini 4 Argon and Gemini 4 Carbon (Google) were used to help write and test code and to draft and edit text. The author directed this use and verified its output. The analysis plan was fixed before the main runs. The code is covered by an automated test suite, which checks the exact solvers against brute-force enumeration and the MPS sampler against exact statevector sampling on small instances. Every number in the text is traced to the archived result files. The author checked all code, results, and text and takes full responsibility for the content of this article.

\appendix

\section{Proofs}
\label{app:proofs}

\begin{proof}[Proof of Lemma~\ref{lem:tw2}]
(i)~Every term of Eq.~\eqref{eq:hf} lies inside a triplet $C_i = \{i, i+1, i+2\}$. The sequence $C_1, \dots, C_{N-2}$, linked along the separators $C_i \cap C_{i+1} = \{i+1, i+2\}$, is a tree decomposition with bags of size three, so $\mathrm{tw} \le 2$. If some $K_i$ is nonzero, the graph contains the triangle $\{i, i+1, i+2\}$, so $\mathrm{tw} = 2$. More generally, $\mathrm{tw} = 2$ exactly when the graph contains a cycle, since graphs of treewidth at most one are forests. A nonzero $J_{i,i+2}$ alone does not suffice: without further couplings it adds a single edge. To find a ground state, set $D_2(s_1, s_2) = h_1 s_1 + h_2 s_2 + J_{1,2} s_1 s_2$ and, for $i = 3, \dots, N$, define the prefix minimum
\begin{equation}
\begin{split}
D_i(s_{i-1}, s_i) = \min_{s_{i-2}} \{&D_{i-1}(s_{i-2}, s_{i-1}) + h_i s_i \\
&+ J_{i-1,i} s_{i-1} s_i + J_{i-2,i} s_{i-2} s_i \\
& + K_{i-2} s_{i-2} s_{i-1} s_i\}.
\end{split}
\end{equation}
It has four states and two choices per step, i.e., eight transitions. Then $E_0 = \min D_N$, and backpointers give $s^*$.

(ii)~This is the case $t = 2$ of Theorem~1(a) of Ref.~\cite{Wainwright2004treewidth}, with the constraints restricted to the hyperedges as noted in Sec.~4.3 there; we give the argument for our variables. Let $m_a$, $m_{ab}$, $m_{abc}$ be the first-, second-, and third-order spin moments on $C_i$, written as $m_a = 2x_a - 1$, $m_{ab} = 2b_{ab} - 1$, and $m_{abc} = 2t_{abc} - 1$ with variables $x$, $b$, $t$ that the relaxation confines to $[0,1]$. The eight inequalities
\begin{equation}
1 + \sum_{\emptyset \neq S \subseteq C_i} \Big(\prod_{a \in S} \tau_a\Big) m_S \ge 0, \qquad \tau \in \{\pm1\}^3,
\label{eq:walsh}
\end{equation}
state that the Walsh--Hadamard transform of the moments is a nonnegative probability vector on $\{\pm 1\}^3$. The proof has three steps.

\emph{One triplet.} Together with the linearization constraints, the inequalities~\eqref{eq:walsh} hold exactly when the moments on $C_i$ are those of a probability distribution $p_i$ on the eight configurations of the triplet. They thus describe the marginal polytope of one triplet; this is the level-3 Sherali--Adams closure~\cite{Sherali1990,Laurent2003}.

\emph{Neighboring triplets.} The triplets $C_i$ and $C_{i+1}$ share the spins $i+1$ and $i+2$, and hence the moments $m_{i+1}$, $m_{i+2}$, and $m_{i+1,i+2}$. These three moments fix the distribution of the two shared spins. The distributions $p_i$ and $p_{i+1}$ therefore have the same marginal $q_i$ on $\{i+1, i+2\}$.

\emph{All spins.} The triplets form a chain in which each spin occurs only in consecutive triplets; this chain is a junction tree. On a junction tree, distributions that agree on their shared spins combine into one distribution on all $N$ spins~\cite{Wainwright2008}:
\begin{equation*}
p(s) = \frac{\prod_{i=1}^{N-2} p_i(s_{C_i})}{\prod_{i=1}^{N-3} q_i(s_{i+1}, s_{i+2})},
\end{equation*}
with $0/0 = 0$. Every feasible point of the relaxation is therefore the moment vector of a probability distribution over spin configurations, i.e., a convex combination of integral points. The relaxation thus equals the convex hull of the feasible spin configurations, and a linear objective attains its minimum at one of these configurations.
\end{proof}

\begin{proposition}
\label{prop:collapse}
In the signed iteration with $h^b_j = \kappa\,\mathrm{sgn}\langle\sigma^z_j\rangle_{\mathrm{CVaR}}$ and $h^x_j = -1$, where ties are resolved to $\pm 1$ as in Sec.~\ref{sec:setting}, the initial state satisfies $|\langle\sigma^z_j\rangle_{\mathrm{init}}| = 1 - \tfrac12\kappa^{-2} + \mathcal{O}(\kappa^{-4})$. For every fixed $\lambda \in [0,1)$, the first-order variational coefficient obeys $|\alpha_1(\lambda)| = \mathcal{O}(((1-\lambda)\kappa)^{-2})$. Hence, for fixed Trotter midpoints $\lambda_m < 1$, fixed $\thc > 0$, and bounded couplings, there is a $\kappa_c(\thc)$ above which all multi-qubit counterdiabatic angles fall below $\thc$, and the truncated last circuit prepares a product state.
\end{proposition}

\begin{proof}
The first statement is the expansion of $\kappa/\sqrt{\kappa^2+1}$.

For the second statement, we first show that the numerator of $\alpha_1$ does not depend on $\kappa$. Use the normalized Frobenius norm $\|A\| = (2^{-N}\mathrm{Tr}\,A^\dagger A)^{1/2}$ and write $\alpha_1 = -\Gamma_1/\Gamma_2$ with $\Gamma_1 = \|[\tilde H_i, H_f]\|^2$ and $\Gamma_2(\lambda) = \|[H(\lambda), [\tilde H_i, H_f]]\|^2$, where $H(\lambda) = (1-\lambda)\tilde H_i + \lambda H_f$~\cite{Sels2017,Cadavid2025}. Split $\tilde H_i = X + \kappa B$ with $X = \sum_j h^x_j\sigma^x_j$ and $B = -\sum_j \mathrm{sgn}\langle\sigma^z_j\rangle_{\mathrm{CVaR}}\,\sigma^z_j$. Since $H_f$ is diagonal, $[B, H_f] = 0$. Hence $O \equiv [\tilde H_i, H_f] = [X, H_f]$ (so that $O_1 = iO$) and $\Gamma_1$ do not depend on $\kappa$. For two-body $H_f$, this also follows from the explicit expression for $\alpha_1$ in the Supplemental Material of Ref.~\cite{Cadavid2025}: its numerator does not contain $h^b$, while its denominator contains terms proportional to $(1-\lambda)^2 (h^b)^2$. The argument below extends this to three-body terms and gives an explicit bound.

Next, we bound the denominator from below. We have $[H(\lambda), O] = (1-\lambda)\kappa\,[B, O] + R(\lambda)$, where $R(\lambda) = (1-\lambda)[X, O] + \lambda[H_f, O]$ is independent of $\kappa$. Let $c = \|[B, O]\|$ and $\rho = \max_{\lambda \in [0,1]}\|R(\lambda)\|$. Here $c > 0$ whenever $H_f$ is not constant: $O$ then contains terms with a $\sigma^y$ factor, which do not commute with $B$. By the triangle inequality, $\Gamma_2(\lambda)^{1/2} \ge (1-\lambda)\kappa c - \rho$. For $(1-\lambda)\kappa > 2\rho/c$ this gives $\Gamma_2 \ge (1-\lambda)^2\kappa^2 c^2/4$ and hence $|\alpha_1(\lambda)| \le 4\Gamma_1/(c^2 (1-\lambda)^2\kappa^2)$. Since every Pauli string of $O$ contains exactly one $\sigma^y$ factor and every coefficient of $B$ has modulus one, one finds $c^2 = 4\Gamma_1$, so the bound reads $|\alpha_1(\lambda)| \le [(1-\lambda)\kappa]^{-2}$. Its prefactor does not depend on the instance; the condition $(1-\lambda)\kappa > 2\rho/c$, under which it holds, does.

Finally, every counterdiabatic rotation angle is a fixed coefficient of $O$ times $\sum_m \dot\lambda_m \alpha_1(\lambda_m)\Delta t$. With fixed $\lambda_m < 1$ and bounded couplings, all angles are therefore bounded by $C/\kappa^2$ for some $C$ independent of $\kappa$, provided that $\kappa > \kappa_0 = \max_m 2\rho/[c\,(1-\lambda_m)]$. They fall below $\thc$ for $\kappa > \kappa_c = \max\{\kappa_0, (C/\thc)^{1/2}\}$. With Trotter end points, the argument applies to the first two steps, and the third has no rotation because $\dot\lambda(T) = 0$.
\end{proof}

The proposition explains the trend that Ref.~\cite{Romero2025} reports for the signed iteration: far fewer entangling gates and an entanglement entropy close to zero (Fig.~7). It does not tell whether the published value $\kappa = 5$ already exceeds $\kappa_c$. Its bound requires $(1-\lambda)\kappa > 2\rho/c$. The last Trotter midpoint lies near $\lambda \approx 0.99$, where $(1-\lambda)\kappa$ is small at $\kappa = 5$, so this condition need not hold there. Section~\ref{sec:sensitivity} therefore checks the case $\kappa = 5$ numerically.

\section{Trotter end points}
\label{app:endpoints}

Evaluating the counterdiabatic coefficients at the end points of the Trotter steps, as in Eq.~(7) of Ref.~\cite{Romero2025}, makes the third step vanish, since $\dot\lambda(T) = 0$. At $N = 433$, the rerun of Sec.~\ref{sec:sensitivity} records the gate counts of every iteration. Under the amplitude convention, the end points give $3176 \to 163$ (folded) and $2308 \to 3$ (unfolded), compared with $3226 \to 290$ and $2764 \to 135$ at the midpoints and the published $2275 \to 496$. Under the halved convention, they give $4900 \to 1743$ and $5139 \to 445$. At $N = 156$, we computed only the gate counts. In iteration~$1$, they follow directly from the angles. In iteration~$11$, we use the bias $h^b_j = 5 s^*_j$ of the exact ground state $s^*$ as a proxy. At the midpoints, this proxy reproduces the mean iteration-$11$ counts of the campaign to within $9\,\%$ at $N = 156$ and $12\,\%$ at $N = 433$; with end points at $N = 433$, it exceeds the counts of the rerun by at most $8\,\%$, or by half a gate where the count is close to zero. At $N = 156$ and $\thc = 0.13$, iteration~$11$ keeps no multi-qubit gate in any variant. In every setting, the end points lower the iteration-$11$ count wherever it is nonzero.

The residual errors of the rerun are as follows. The six comparisons form a separate family with its own Holm correction. The mean $\DS$ of the folded circuit decreases by $0.0010$ (amplitude) and $0.0017$ (halved). The circuit is better than the product-state EDA on all $30$ seeds under both conventions. The triplet FDA is better than the folded circuit under the amplitude convention ($\Delta\DS = +0.0151$, $p = 3.9\times10^{-7}$, circuit better on $3$ of $30$ seeds) and better than the unfolded circuit under both conventions ($p \le 1.1\times10^{-4}$). Under the halved convention, no difference between the folded circuit and the triplet FDA is detectable ($\Delta\DS = -0.0024$, $95\,\%$ CI $[-0.0048, 0.0001]$, $p = 0.073$, circuit better on $19$ of $30$ seeds). In this setting, the circuit has the lower mean $\DS$ ($0.0234$ versus $0.0257$) and the higher $\AR$ on all $30$ seeds.

\end{document}